\documentclass[aps,prl,reprint,superscriptaddress,amsmath,amssymb,nofootinbib,floatfix,longbibliography,raggedbottom]{revtex4-2}

\usepackage[T1]{fontenc}
\usepackage{lmodern}
\usepackage{graphicx,microtype}
\usepackage[colorlinks=true,linkcolor=blue,citecolor=blue,urlcolor=blue]{hyperref}
\usepackage{orcidlink}

\hypersetup{pdfauthor={Kevin Goldstein, Vishnu Jejjala, Suresh Nampuri}}
\hypersetup{pdftitle={Compact AdS7 black holes with arbitrarily small isoperimetric ratio}}

\newcommand{\Riso}{\mathcal R}
\newcommand{\Ncal}{\mathcal N}

\newcommand{\Schw}{\text{Schw}}
\newcommand{\Kerr}{\text{Kerr}}

\begin{document}

\title{Compact \texorpdfstring{AdS$_\mathbf{7}$}{AdS7} black holes with arbitrarily small isoperimetric ratio}

\author{Kevin Goldstein\,\orcidlink{0000-0002-7872-0580}}
\email{kevin.goldstein@wits.ac.za}
\affiliation{Mandelstam Institute for Theoretical Physics, School of Physics, University of the Witwatersrand, Johannesburg, South Africa}
\affiliation{National Institute for Theoretical and Computational Sciences (NITheCS), Gauteng, South Africa}

\author{Vishnu Jejjala\,\orcidlink{0000-0003-2603-6717}}
\email{vishnu.jejjala@gmail.com}
\affiliation{Mandelstam Institute for Theoretical Physics, School of Physics, University of the Witwatersrand, Johannesburg, South Africa}
\affiliation{National Institute for Theoretical and Computational Sciences (NITheCS), Gauteng, South Africa}

\author{Suresh Nampuri\,\orcidlink{0000-0003-1378-4644}}
\email{nampuri@gmail.com}
\affiliation{Center for Mathematical Studies, Faculdade de Ci\^encias, Universidade de Lisboa, Edf.\ C6, Campo Grande, 1749-016 Lisboa, Portugal}

\begin{abstract}
The reverse isoperimetric inequality conjectures that Schwarzschild--AdS maximizes black hole entropy at fixed thermodynamic volume.
We construct analytic counterexamples in seven-dimensional gauged supergravity with smooth compact spherical horizons, causal exteriors, and positive temperature and volume.
For every nonzero dimensionless charge, a correlated limit of small rotation and small gauge coupling makes the isoperimetric ratio approach any prescribed value in $(0,1)$; its infimum is therefore zero.
Proposed refinements incorporating angular momentum also fail.
The volume uses the conventional variation of the gauge coupling, which also varies the linked matter couplings.
Every counterexample has finite AdS radius and Bekenstein--Hawking entropy.
Compactness and geometric regularity thus do not suffice to enforce the proposed entropy bounds.
\end{abstract}
\maketitle

\noindent\textit{Introduction.}\quad
Black hole thermodynamics assigns an entropy to the horizon area, but the meaning of black hole volume is less direct.
When the cosmological constant is treated as a pressure, the mass becomes enthalpy and its pressure derivative defines a thermodynamic volume~\cite{Kastor:2009wy}.
Cveti\v{c}, Gibbons, Kubiz\v{n}\'ak, and Pope conjectured that this volume constrains the entropy through the reverse isoperimetric inequality (RII)~\cite{Cvetic:2010jb}:
\begin{equation}
 \Riso=\left(\frac{(D-1)V}{\omega_{D-2}}\right)^{1/(D-1)}
 \left(\frac{\omega_{D-2}}{A}\right)^{1/(D-2)}\geq1\,.
 \label{eq:rii}
\end{equation}
Here, $A$ is the horizon area and $\omega_{D-2}$ is the area of the unit sphere.
For the Bekenstein--Hawking entropy $S=A/(4G_D)$, the inequality says that Schwarzschild--AdS maximizes entropy at fixed $V$.

The RII holds for Kerr--AdS and many charged black holes~\cite{Cvetic:2010jb}.
Ultraspinning constructions yield violations with noncompact horizons of finite area, motivating a restriction to compact horizons~\cite{Hennigar:2014cfa,Hennigar:2015cja}.
More recently, Amo, Frassino, and Hennigar proposed stronger inequalities incorporating angular momentum and tested them on several families, including charged rotating AdS$_7$ black holes~\cite{Amo:2023bbo}.

Compact counterexamples with $S=A/4$ also occur among charged BTZ-like solutions of Einstein gravity coupled to nonlinear electrodynamics~\cite{Dehghani:2023yph}.
Their logarithmic electromagnetic falloff introduces a radial cutoff $R_0$ into the mass prescription.
Identifying $R_0$ with the AdS radius gives $\Riso<1$ where $V>0$.
Treating $R_0$ independently adds a thermodynamic conjugate pair and gives $\Riso=1$ when it is held fixed in the pressure derivative.
The family considered here has no independent radial cutoff; its pressure variation follows the linked couplings of the gauged supergravity theory.

We show that smooth compact horizons do not restore these bounds in conventional gauged supergravity.
Using the same thermodynamic prescription as~\cite{Cvetic:2010jb,Amo:2023bbo}, we construct regular AdS$_7$ black holes for which
\begin{equation}
 \inf\Riso=0\,,\qquad T>0\,,\qquad V>0\,.
 \label{eq:result}
\end{equation}
The horizons are smooth $S^5$ and the entropy is $A/4$ in units $G_7=1$.
The construction is analytic and establishes causality throughout the exterior.
It also violates both rotating refinements, with a physical Kerr--AdS comparator whose existence is proved below.

The underlying volume divergence as $g\to0$ was identified in~\cite{Cvetic:2010jb}.
Here, we turn this divergence into controlled analytic families with arbitrarily small positive isoperimetric ratios and regular compact horizons.
The inequalities fail at finite $g>0$, without using a divergent volume or a limiting spacetime as the counterexample.

\noindent\textit{Thermodynamic convention and mechanism.}\quad
We use Chow's rotating black holes in the $U(1)^2$ truncation of seven-dimensional $SO(5)$ gauged supergravity~\cite{Chow:2007ts}, with equal electric charges and three equal rotation parameters $a_i=a$.
The common angular momentum and angular velocity are $J$ and $\Omega$, respectively; we write $Q=Q_1+Q_2$ and $\Phi_1=\Phi_2=\Phi$.
With the mass normalized to vanish in the AdS vacuum,
\begin{equation}
 P=\frac{15g^2}{8\pi}\,,\qquad
 V=\left(\frac{\partial M}{\partial P}\right)_{S,J_i,Q_1,Q_2}\,.
 \label{eq:volume-definition}
\end{equation}
The single parameter $g$ fixes the scalar potential, the topological mass, and the odd-dimensional self-duality condition together~\cite{Chow:2007ts}.
The derivative in~\eqref{eq:volume-definition} varies these linked couplings along the known gauged theory.
This is the convention of~\cite{Cvetic:2010jb,Amo:2023bbo}; independently varying cosmological and topological couplings would define a different thermodynamic problem.
Chow's solution does not supply the independent variations needed to take a pressure derivative at fixed topological coupling; that derivative would require an enlarged solution family.

The extended first law and Smarr relation give~\cite{Kastor:2009wy,Cvetic:2010jb}
\begin{equation}
 V=\frac{5(TS+3\Omega J)+4\Phi Q-4M}{2P}\,.
 \label{eq:volume}
\end{equation}
The End Matter gives the exact thermodynamic functions and rational volume, while the Supplemental Material checks this expression directly against the first law~\cite{SupplementalMaterial}.
At fixed bare $(r_+,a,q)$, where $q$ is the metric charge parameter,
\begin{equation}
 V=-\frac{\pi^3q^2a^3}{30g[(r_+^2+a^2)^3+qr_+^2]}+O(1)
 \quad(g\to0)\,.
 \label{eq:pole}
\end{equation}
The odd-dimensional self-duality constraint allows terms linear in $g$; the pressure derivative, with $P\propto g^2$, then produces $1/g$~\cite{Cvetic:2010jb}.
For positive $a$ and $g$, this contribution lowers $V$.
It can remain finite as the rotation and coupling vanish together, even though the horizon area approaches a nonzero value.

\noindent\textit{Analytic counterexamples.}\quad
Introduce the dimensionless parameters
\begin{equation}
 \alpha=\frac a{r_+}\,,\qquad e=\frac q{r_+^4}\,,\qquad h=gr_+\,.
 \label{eq:parameters}
\end{equation}
Length scaling leaves $\Riso$ invariant, so we set $r_+=1$ during the construction.
Fix any $e>0$ and any desired $0<\rho<1$.
Define
\begin{align}
 v_0&=\frac{(1+e)(e+5)}{30}\,,&
 C&=\frac{e^2}{30(1+e)}\,,\nonumber\\
 W&=\frac{(1+e)^{6/5}}6\,,&
 c&=\frac{C}{v_0-\rho W}\,.
 \label{eq:cchoice}
\end{align}
Strict concavity gives $(1+e)^{1/5}<1+e/5$, hence $v_0>W>0$ and $c>0$.
Take the path
\begin{equation}
 \alpha=\epsilon\,,\qquad h=c\epsilon^3\,,\qquad \epsilon\to0^+\,.
 \label{eq:path}
\end{equation}
This regime has $a/r_+\ll1$ and $gr_+\ll1$ at fixed $e=q/r_+^4>0$.
Substituting into the exact thermodynamic functions yields
\begin{align}
 \frac A{\pi^3}&\longrightarrow1+e\,,&
 \frac V{\pi^3}&\longrightarrow v_0-\frac Cc=\rho W\,,\nonumber\\
 T&\longrightarrow\frac1{\pi(1+e)}\,,&
 \frac M{\pi^2}&\longrightarrow\frac{5+8e}{16}\,,\nonumber\\
 \frac J{\pi^2}&=\frac{1+e}{8}\epsilon+O(\epsilon^3)\,.
 \label{eq:limits}
\end{align}
In the exact volume~\eqref{eq:em-compactvolume}, the only singular factor is $z^2/t$, with $z=a^2$ and $t=ag$.
Along~\eqref{eq:path} it is exactly $1/c$, giving the limit without exchanging independent limits.
In particular,
\begin{equation}
 \Riso^6=\frac{6V/\pi^3}{(A/\pi^3)^{6/5}}
 \longrightarrow\rho<1\,.
 \label{eq:Rlimit}
\end{equation}
Strict positivity of $M,T,V$ and strict RII violation persist at sufficiently small finite $\epsilon$.
For fixed $e$, the corresponding open interval is
\begin{equation}
 c_-\equiv\frac{C}{v_0}<c<\frac{C}{v_0-W}\equiv c_+\,.
 \label{eq:window}
\end{equation}
Below its lower endpoint the limiting volume is negative; those states are not used in the isoperimetric comparison.

\begin{figure*}[t]
\centering
\includegraphics[width=0.98\textwidth]{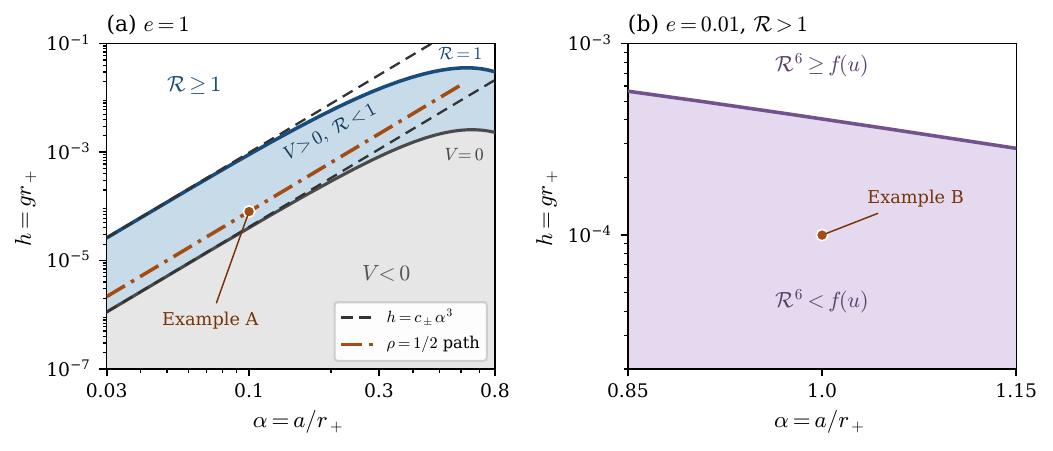}
\caption{\textsf{
Finite counterexamples in two charge slices, with $\alpha=a/r_+$, $e=q/r_+^4$, and $h=gr_+$.
(a) At $e=1$, blue denotes $V>0$, $\Riso<1$; gray denotes $V<0$.
Dashed curves are the small rotation asymptotes $h=c_\pm\alpha^3$ from~\eqref{eq:window}; the orange $\rho=1/2$ path contains Example~A at $(\alpha,h)=(0.1,7.991678\ldots\times10^{-5})$.
(b) At $e=0.01$, every displayed state has $V>0$ and $\Riso>1$; purple denotes failure of the rotating bound~\eqref{eq:intermediate} and contains Example~B.
Example~B is at $(\alpha,h)=(1,10^{-4})$.
Solid curves are exact thermodynamic saturation boundaries evaluated numerically; in (b) the curve is at finite charge $e=0.01$, rather than the fixed-$\kappa$ small charge limit discussed in the text.
Both rectangles have $M,T>0$ and regular causal exteriors, certified by rational polynomial bounds~\cite{SupplementalMaterial}.
The horizontal scale is logarithmic in (a) and linear in (b); both vertical scales are logarithmic.
Codex (OpenAI) assisted with the plotting code.}}
\label{fig:domain}
\end{figure*}

\noindent\textit{Regularity and causality.}\quad
Existence of a horizon alone is insufficient for a counterexample.
We establish uniform control of the full exterior using the polynomial structure of the equal spin metric~\cite{Chow:2007ts,SupplementalMaterial}.
Set $x=r^2$, $b=x+a^2$, $H=1+q/b^2$, and $\Xi=1-a^2g^2$.
The radial and angular polynomials are
\begin{align}
 F(x)&=(1+g^2x)b^3+qg^2x(2x+3a^2)\nonumber\\
 &\quad-2qga^3+q^2g^2-2mx\,,\nonumber\\
 \Ncal(x)&=[b^3+q(x-a^3g)]^2-a^2b^2F(x)\,.
 \label{eq:polynomials}
\end{align}
The horizon equation fixes $m$ by $F(1)=0$, with $m\to1/2$ along~\eqref{eq:path}.
Writing $y=x-1$, the limits are
\begin{equation}
 \begin{split}
 F(1+y)&\longrightarrow2y+3y^2+y^3\,,\\
 \Ncal(x)&\longrightarrow x^2(x^2+e)^2\,.
 \end{split}
 \label{eq:polynomial-limits}
\end{equation}
The coefficients of $y,y^2,y^3$ in $F(1+y)$ remain positive for small $\epsilon$, and its quartic coefficient is exactly $g^2>0$.
Thus $x=1$ is a simple outermost horizon.
All seven coefficients of the limiting $\Ncal(1+y)$ are strictly positive, so $\Ncal(x)>0$ for every $x\geq1$ at sufficiently small $\epsilon$.
The finite number of coefficient conditions makes these statements uniform on the unbounded exterior.

The remaining metric factors satisfy $H,b,\Xi>0$.
The angular metric is positive definite, and
\begin{equation}
 g^{tt}=-H^{-2/5}\frac{\Ncal(x)}{xb^2F(x)}<0\qquad(x>1)\,.
 \label{eq:globaltime}
\end{equation}
The nonperiodic coordinate $t$ is therefore a global time function, excluding closed causal curves.
The standard Hopf identifications give a smooth compact $S^5$ horizon, with a regular extension across its simple zero.
Since $m,q>0$, the charge parameter $q=2m\sinh^2\delta$ also corresponds to real $\delta$.
At each sufficiently small finite $\epsilon$, the coefficient and thermodynamic inequalities are strict.
Regularity, positive volume, and RII violation therefore persist in an open neighborhood in the equal spin, equal charge parameter space.

For any prescribed $\eta>0$, choose $0<\rho<\min(1,\eta^6)$ and then sufficiently small positive $\epsilon$.
The resulting regular black hole has $\Riso<\eta$, proving~\eqref{eq:result} without requiring a zero-volume state.
By length scaling, the entropy at any fixed $V_0>0$ satisfies
\begin{equation}
 S=S_{\Schw}(V_0)\Riso^{-5}
 \label{eq:unbounded}
\end{equation}
and is unbounded across the extended family.
This rescaling allows pressure to vary; it does not establish unbounded entropy at simultaneously fixed $V$ and $P$.

\noindent\textit{Rotating refinements.}\quad
The intermediate inequality of~\cite{Amo:2023bbo} is
\begin{equation}
 \Riso^6\geq f(u)=(1-u)^{-2/5}\left(1+\frac{2u}{3}\right)^{-3/5}\,,
 \label{eq:intermediate}
\end{equation}
where $u=2\pi J_{\min}^2/(MV)$, $J_{\min}=\min_i|J_i|$, and we use $0\leq u<1$.
Along~\eqref{eq:path}, $u=O(\epsilon^2)>0$.
Since $f(u)>f(0)=1$ on this branch, $\Riso<1$ violates~\eqref{eq:intermediate}.

A stronger conjecture asserts
\begin{equation}
 A(M,J_i,V)\leq A_{\Kerr}(M,J_i,V)
\end{equation}
whenever the matching Kerr--AdS black hole exists~\cite{Amo:2023bbo}.
Pressure is not held fixed in this comparison.
At the limiting target values in~\eqref{eq:limits}, a Schwarzschild--AdS comparator has
\begin{equation}
 r_K=(6\rho W)^{1/6}\,,\qquad
 g_K^2=\frac1{r_K^2}\left(\frac{5+8e}{5r_K^4}-1\right)>0\,.
 \label{eq:comparator}
\end{equation}
It is nonextremal, and the Kerr--AdS thermodynamic map $(r_K,a_K,g_K)\mapsto(V_K,J_K,M_K)$ has a nonzero Jacobian at $a_K=0$~\cite{Gibbons:2004ai,SupplementalMaterial}.
The inverse function theorem therefore supplies a physical comparator for every sufficiently small positive $\epsilon$.
Its entropy obeys
\begin{equation}
 \frac{S_K}{S}\longrightarrow\rho^{5/6}<1\,,
 \label{eq:stronggap}
\end{equation}
proving strict violation at finite $g$.
Moreover, every Kerr--AdS comparator obeys $S_K\leq S_{\Schw}(V)<S$, so the violation is independent of the comparator branch.

The two inequalities can also be separated analytically.
At fixed $0<\alpha<\sqrt2$, the path $e=\epsilon$, $h=\kappa\epsilon^2$ admits an open range of finite $\kappa$ for which $\Riso>1$ but~\eqref{eq:intermediate} fails~\cite{SupplementalMaterial}.
Figure~\ref{fig:domain} marks both types of finite example.
Their exact parameter choices are collected in the End Matter.
Example~A has $(\alpha,e)=(0.1,1)$, $\rho=1/2$, and $h=c\alpha^3$, giving $\Riso=0.896671\ldots$.
Example~B has $(\alpha,e,h)=(1,0.01,10^{-4})$, giving
\begin{equation}
 1<\Riso^6=1.053946\ldots<f(u)=1.055679\ldots\,.
 \label{eq:exampleB}
\end{equation}
These examples illustrate the analytic results; the existence arguments do not depend on numerical searches.

\noindent\textit{Discussion.}\quad
The violation arises because the thermodynamic volume responds to linked matter couplings as well as to the cosmological constant.
A regular geometric limit can therefore retain a finite, path-dependent pressure response.
In the present family the contribution proportional to $-q^2a^3/g$ tunes this response while the horizon area remains finite.
Compactness, the area law, and exterior regularity do not impose a positive lower bound on $\Riso$ in this conventional supergravity setting.
The same construction admits regular black holes with $V<0$ for $0<c<c_-$.
Those states lie outside the positive volume domain used for the counterexamples.

The linear dependence on $g$ allowed by seven-dimensional self-duality distinguishes this mechanism from the standard AdS$_5$ solutions of minimal and $U(1)^3$ gauged supergravity~\cite{Chong:2005hr,Wu:2011gq}.
Their Chern--Simons couplings are independent of $g$, and their thermodynamic quantities are smooth in $g^2$ near a regular ungauged limit.
The pressure derivative then has no analogous $1/g$ pole~\cite{Cvetic:2010jb,SupplementalMaterial}.
This contrast does not establish an entropy bound throughout those five-dimensional families.

The family also clarifies the conjectured absence of smooth asymptotically flat limits of super-entropic black holes~\cite{Mann:2026bkz}.
At fixed $e$ and $r_+=1$, the metric along~\eqref{eq:path} approaches the same regular asymptotically flat static charged geometry for every $c$, whereas $V/\pi^3\to v_0-C/c$ depends on the path.
An unrestricted geometric reading of that conjecture therefore requires qualification, consistent with the seven-dimensional subtlety noted there.
The full family has no path-independent continuous volume extension to this endpoint; taking the static branch first instead gives $V/\pi^3=v_0$ and $\Riso^6=v_0/W>1$~\cite{SupplementalMaterial}.

These horizons are small only relative to the AdS radius: $\Riso$ and the regularity conditions depend on $(\alpha,e,h)$ alone.
The theory is a consistent truncation of eleven-dimensional supergravity on $S^4$~\cite{Pernici:1984xx,Nastase:1999kf}, where its black holes describe $N$ rotating M5-branes~\cite{Bobev:2023bxl} and $g^{-1}=2\ell_{11}(\pi N)^{1/3}$, with $\ell_{11}$ the Planck length~\cite{Maldacena:1997re}.
For $N\gg h^{-3}$ the counterexamples have $\ell_{11}\ll r_+\ll g^{-1}$ and lie within classical supergravity~\cite{SupplementalMaterial}.

The embedding also fixes the meaning of the pressure variation.
The only dimensionless coupling is $G_7g^5=3\pi^2/(16N^3)$~\cite{Bobev:2023bxl}, so varying $g$ at fixed $G_7$ changes the number of M5-branes, as in holographic readings of the extended first law~\cite{Karch:2015rpa}, and does so effectively continuously at the large $N$ required here.
The scalar potential, topological mass, and self-duality condition are all fixed by this single parameter.
The linked variation is therefore the only one available within this family of vacua, and $V$ measures the response to changing $N$ rather than a property of one spacetime.

Geometric regularity does not establish thermodynamic or dynamical stability.
Example~A has positive heat capacity $C_{V,J_i,Q}$, so the negative-$C_V$ criterion~\cite{Johnson:2019mdp} does not describe this state in the specified ensemble.
Its adiabatic compressibility is negative~\cite{SupplementalMaterial}, consistent with the broader instability proposal that includes mechanical response~\cite{Mann:2026bkz}.
The result does not settle a bound restricted to vacuum Einstein gravity or to a different pressure variation.
The implication for universal entropy--volume bounds is that their domain must specify the matter couplings and their thermodynamic variation, even for smooth compact black holes.

\noindent\textit{Data availability.}\quad
The exact formulas and finite example parameters are given in the End Matter, with detailed derivations and checks in the Supplemental Material.
Scripts and data reproducing Figure~\ref{fig:domain} and the finite examples are supplied in the accompanying \href{https://github.com/kevin-goldstein/isoperimetric-counterexample}{source archive}.

\noindent\textit{Acknowledgments.}\quad
VJ is supported by the South African Research Chairs Initiative of the Department of Science, Technology, and Innovation and the National Research Foundation (grant 78554).
The authors acknowledge the use of Codex and GPT (OpenAI) as research assistants and Claude (Anthropic) and Gemini (Google) for internal refereeing.

\nocite{Chow:2007ts,Kastor:2009wy,Cvetic:2010jb,Cvetic:2010jb,Dehghani:2023yph,Amo:2023bbo,Cvetic:2010jb,Cvetic:2010jb,Mann:2026bkz,Gibbons:2004ai,Cvetic:2010jb,Cvetic:2010jb,Cvetic:2010jb,Chong:2005hr,Wu:2011gq,Cvetic:2010jb,Johnson:2019mdp,Mann:2026bkz,Dehghani:2023yph,Pernici:1984xx,Nastase:1999kf,Bobev:2023bxl,Maldacena:1997re,Bobev:2023bxl,Hubeny:2002xn}

\bibliography{refs}

\onecolumngrid
\clearpage
\begin{center}\textbf{END MATTER}\end{center}

\twocolumngrid
\setcounter{equation}{0}
\renewcommand{\theequation}{A\arabic{equation}}
\renewcommand{\theHequation}{A\arabic{equation}} 

\noindent\textit{Exact thermodynamics.}\quad
The following expressions make the limiting construction and finite examples directly reproducible.
We set $G_7=r_+=1$, take all three rotation parameters equal to $a$, and keep the two electric charges equal.
Thus $(\alpha,e,h)=(a,q,g)$, where $q$ is the shared metric charge parameter and $Q=Q_1+Q_2$ is the combined Page charge.
Define the horizon quantities
\begin{equation}
 b_+=1+a^2\,,\quad D_+=b_+^3+q(1-a^3g)\,,\quad
 \Xi=1-a^2g^2\,.
 \label{eq:em-definitions}
\end{equation}
The horizon equation $F(1)=0$ fixes the mass parameter:
\begin{equation}
 \begin{split}
 2m={}&(1+g^2)b_+^3+qg^2(2+3a^2)\\
 &-2qga^3+q^2g^2\,.
 \end{split}
 \label{eq:em-massparameter}
\end{equation}
Chow's thermodynamic quantities~\cite{Chow:2007ts}, with the mass vanishing in the AdS vacuum and angular velocities measured in a nonrotating frame at infinity, reduce to
\begin{align}
 M&=\frac{\pi^2}{8\Xi^3}\left[\frac{6m}{\Xi}-m+\frac{5q}{2}\right.\nonumber\\
 &\left.\qquad+\frac{3q}{2}\left(4-\Xi-\frac{2(1+2a^3g^3)}{\Xi}\right)\right]\,,
 \label{eq:em-mass}\\
 J&=\frac{\pi^2}{4\Xi^4}\left[a\left(m+\frac q2\right)-\frac{qga^2}{2}(1+ag)^2\right]\,,
 \label{eq:em-angularmomentum}\\
 S&=\frac{\pi^3D_+}{4\Xi^3}\,,\qquad
 Q=\frac{\pi^2\sqrt{q(q+2m)}}{2\Xi^3}\,,
 \label{eq:em-entropycharge}\\
 T&=\frac{3(1+g^2)b_+^2-b_+^3+2q(g^2+ga^3)-q^2g^2}{2\pi D_+}\,,
 \label{eq:em-temperature}\\
 \Omega&=\frac{a[(1+g^2)b_+^2+qg^2]-qga^2}{D_+}\,,
 \label{eq:em-angularvelocity}\\
 \Phi&=\frac{\sqrt{q(q+2m)}}{D_+}\,.
 \label{eq:em-electricpotential}
\end{align}
Here, $J$ is each of the three equal angular momenta, and $\Phi$ is the common electric potential.

\noindent\textit{Compact volume formula.}\quad
Set $z=a^2$, $t=ag\ne0$, $X=1-t^2=\Xi$, and $D=(1+z)^3+q(1-zt)=D_+$.
Substitution into~\eqref{eq:volume} gives, with $\Riso$ defined for $V>0$,
\begin{align}
 \frac V{\pi^3}&=\frac{\mathcal W}{30X^4D}\,,\qquad
 \frac A{\pi^3}=\frac D{X^3}\,,\nonumber\\
 \Riso^{30}&=\frac{\mathcal W^5}{3125X^2D^{11}}\,,
 \label{eq:em-compactvolume}
\end{align}
where $\mathcal W=\mathcal W_0+q\mathcal W_1+q^2\mathcal W_2+q^3\mathcal W_3$ and
\begin{align}
 \mathcal W_0&=(1+z)^6(5+3z-2t^2)\,,\nonumber\\
 \mathcal W_1&=(1+z)^3(1-zt)(11+9z-2t^2)\,,\nonumber\\
 \mathcal W_2&=-zt^3+t^2(9z^3+15z^2+6z+2)\nonumber\\
 &\quad-11tz(z+1)+9z+7-\frac{z^2}{t}\,,\nonumber\\
 \mathcal W_3&=1+2t^2-3zt^3\,.
 \label{eq:em-volumePolynomial}
\end{align}
The only singular term at $t=0$ is $-z^2/t$ in $\mathcal W_2$.
Along~\eqref{eq:path}, $z=\epsilon^2$ and $t=c\epsilon^4$, so $z^2/t=1/c$ exactly.
This identity removes the apparent singularity and directly yields the volume limit in~\eqref{eq:limits}.
The remaining limits follow from~\eqref{eq:em-massparameter}--\eqref{eq:em-electricpotential}.

\noindent\textit{Parameters of Examples A and B.}\quad
Example~A has
\begin{equation}
 \begin{split}
 a&=\frac1{10}\,,\qquad q=1\,,\\
 g&=\frac{1}{1000\bigl(24-10\,2^{1/5}\bigr)}\\
  &=7.991678137669438\ldots\times10^{-5}\,.
 \end{split}
 \label{eq:parametersA}
\end{equation}
These values follow from~\eqref{eq:cchoice} and~\eqref{eq:path} with $e=1$, $\rho=1/2$, and $\epsilon=1/10$.
Example~B has
\begin{equation}
 a=1\,,\qquad q=\frac1{100}\,,\qquad g=\frac1{10000}\,.
 \label{eq:parametersB}
\end{equation}
It lies on the small charge path $e=\epsilon$, $h=\kappa\epsilon^2$ with $\alpha=\kappa=1$ and $\epsilon=1/100$.
These are the points marked in Figure~\ref{fig:domain}.
Both have positive mass, temperature, and thermodynamic volume and regular causal exteriors.
The full thermodynamic table and exact regularity checks are given in the Supplemental Material~\cite{SupplementalMaterial}.

\end{document}


\title{Supplemental Material for\texorpdfstring{\\}{: }Compact \texorpdfstring{AdS$_\mathbf{7}$}{AdS7} black holes with arbitrarily small isoperimetric ratio}

\author{Kevin Goldstein\,\orcidlink{0000-0002-7872-0580}}
\email{kevin.goldstein@wits.ac.za}
\affiliation{Mandelstam Institute for Theoretical Physics, School of Physics, University of the Witwatersrand, Johannesburg, South Africa}
\affiliation{National Institute for Theoretical and Computational Sciences (NITheCS), Gauteng, South Africa}

\author{Vishnu Jejjala\,\orcidlink{0000-0003-2603-6717}}
\email{vishnu.jejjala@gmail.com}
\affiliation{Mandelstam Institute for Theoretical Physics, School of Physics, University of the Witwatersrand, Johannesburg, South Africa}
\affiliation{National Institute for Theoretical and Computational Sciences (NITheCS), Gauteng, South Africa}

\author{Suresh Nampuri\,\orcidlink{0000-0003-1378-4644}}
\email{nampuri@gmail.com}
\affiliation{Center for Mathematical Studies, Faculdade de Ci\^encias, Universidade de Lisboa, Edf.\ C6, Campo Grande, 1749-016 Lisboa, Portugal}

\maketitle

Our code is available at \href{https://github.com/kevin-goldstein/isoperimetric-counterexample}{\texttt{https://github.com/kevin-goldstein/isoperimetric-counterexample}}.

\section{Conventions and thermodynamic volume}\label{sec:setup}
We give the thermodynamic expressions, exterior regularity arguments, and secondary results used in the main text.
All black holes belong to the $U(1)^2$ truncation of seven-dimensional $SO(5)$ gauged supergravity, with two equal electric charges and three equal angular momenta~\cite{Chow:2007ts}.
We set $G_7=1$ and use
\begin{equation}
 P=\frac{15g^2}{8\pi}\,,\qquad S=\frac A4\,,\qquad\omega_5=\pi^3\,,\qquad
 \Riso^6=\frac{6V/\pi^3}{(A/\pi^3)^{6/5}}\,.
 \label{eq:conventions}
\end{equation}
The reverse isoperimetric inequality (RII) is $\Riso\geq1$.
The mass is Chow's $M=E$, vanishing at $m=q=0$, without an additional AdS vacuum energy; angular velocities refer to a frame nonrotating at infinity.
We use the combined Page charge $Q=Q_1+Q_2$, where $Q_1=Q_2$ and $\Phi_1=\Phi_2=\Phi$, so $\sum_I\Phi_I\,\dd Q_I=\Phi\,\dd Q$.
The metric charge parameter $q=2m\sinh^2\delta$ is distinct from $Q$.
Each angular momentum and angular velocity is denoted by $J$ and $\Omega$.
The extended first law and Smarr relation give~\cite{Kastor:2009wy,Cvetic:2010jb}
\begin{align}
 \dd M&=T\,\dd S+3\Omega\,\dd J+\Phi\,\dd Q+V\,\dd P\,,\label{eq:firstlaw}\\
 V&=\frac{5(TS+3\Omega J)+4\Phi Q-4M}{2P}\,,\label{eq:volume}\\
 V&=\frac{M_g-TS_g-3\Omega J_g-\Phi Q_g}{15g/(4\pi)}\,.\label{eq:volumederivative}
\end{align}
The derivatives in the last equation are taken at fixed bare $(r_+,a,q)$, after eliminating $m$ with the horizon equation.
The subtraction terms are essential because these bare parameters do not hold $(S,J_i,Q)$ fixed.
The single parameter $g$ fixes the scalar potential, topological mass, and odd-dimensional self-duality condition together, and the pressure derivative varies these linked couplings together.
This is the convention of Section~4.2.3 of~\cite{Cvetic:2010jb} and Section~VI~F of the Supplemental Material in the arXiv version of~\cite{Amo:2023bbo}.
Our $M,A,J,Q$ are the equal spin specialization of Equations~(45)--(47) there, with the definitions in Equation~(48).
An independent variation of the cosmological and topological couplings would require an enlarged family that is not specified by Chow's solution.

The thermodynamic convention also distinguishes these solutions from earlier compact counterexamples in nonlinear electrodynamics~\cite{Dehghani:2023yph}.
For charged BTZ-like black holes, identifying the radial cutoff in the mass prescription with the AdS radius gives $\Riso<1$ in the positive volume domain.
Varying that cutoff independently instead gives an additional conjugate pair and $\Riso=1$ when it is held fixed in the pressure derivative.
No independent radial cutoff enters the gauged supergravity family used here.

The length scaling and dimensionless parameters are
\begin{align}
 (r_+,a_i)&\mapsto\lambda(r_+,a_i)\,,\qquad(m,q)\mapsto\lambda^4(m,q)\,,\qquad g\mapsto g/\lambda\,,\label{eq:scaling}\\
 \alpha&=a/r_+\,,\qquad e=q/r_+^4\,,\qquad h=gr_+\,.\label{eq:dimensionless}
\end{align}
The ratio $\Riso$ is invariant under this scaling, and we set $r_+=1$ when constructing the two analytic families.
For reference, the intermediate rotating bound of~\cite{Amo:2023bbo} is
\begin{equation}
 \Riso^6\geq f(u)=(1-u)^{-2/5}\left(1+\frac{2u}{3}\right)^{-3/5}\,,\qquad
 u=\frac{2\pi J_{\min}^2}{MV}\,,\qquad J_{\min}=\min_i|J_i|\,.
 \label{eq:intermediate}
\end{equation}
We use only $0\leq u<1$, where both bases are positive.
Regular black holes with sufficiently small positive $V$ can have $u>1$; no extension of this bound to that region is assumed.
The stronger conjecture is $A(M,J_i,V)\leq A_{\Kerr}(M,J_i,V)$ whenever a physical Kerr--AdS comparator exists.
Pressure is not held fixed in this comparison.

\section{Metric and exact thermodynamics}\label{app:thermo}
\subsection{Equal spin geometry}\quad\label{app:metric}
For the equal spin geometry, define
\begin{equation}
 x=r^2\,,\qquad b=x+a^2\,,\qquad \Xi=1-a^2g^2\,,\qquad
 H=1+\frac q{b^2}\,,\qquad \Dcal(x)=b^3+q(x-a^3g)\,.
 \label{eq:metricdefs}
\end{equation}
The radial and angular polynomials are
\begin{align}
 F(x)&=(1+g^2x)b^3+qg^2x(2x+3a^2)-2qga^3+q^2g^2-2mx\,,
 \label{eq:F}\\
 \Ncal(x)&=\Dcal(x)^2-a^2b^2F(x)\,.
 \label{eq:N}
\end{align}
The horizon equation is $F(r_+^2)=0$.
Write $\dd s^2=H^{2/5}\dd\hat s^2$ and use the Hopf one-form $\sigma=\dd\psi+\mathcal A$ over $\CP^2$, with $\psi$ of period $2\pi$ and $\dd\mathcal A=2\mathcal J$.
Here, $\mathcal J$ is the K\"ahler form of the Fubini--Study metric normalized by $\text{Ric}=6g_{\rm FS}$, so $\dd\Sigma_4^2+\sigma^2$ is the unit round $S^5$ metric.
Using the definitions in~\eqref{eq:metricdefs}, introduce
\begin{equation}
 B=b^2+q\,,\qquad L=(1+g^2x)b^2+qg^2x-qag\,.
 \label{eq:metricaux}
\end{equation}
Chow's Equation~(3.10) takes the form
\begin{equation}
 \dd s^2=H^{2/5}\left\{
 \frac{xb^2}{F}\dd r^2+\frac b\Xi\dd\Sigma_4^2
 +\frac{-Fb^2(\dd t-a\sigma)^2+(aL\dd t-\Dcal\sigma)^2}
 {\Xi^2xB^2}\right\}\,.
 \label{eq:fullmetric}
\end{equation}
The Fubini--Study metric and Hopf fiber have the normalization specified in this section.
Equivalently, $\sigma=\sum_{i=1}^3\mu_i^2\dd\phi_i$, with $\sum_i\mu_i^2=1$ and each $\phi_i$ of period $2\pi$.
The unit round metric is $\dd\Sigma_4^2+\sigma^2$, with volume $\pi^3$.
The algebraic identity
\begin{equation}
 \Dcal-a^2L=x\Xi B
 \label{eq:blockidentity}
\end{equation}
reproduces~\eqref{eq:metricblock} and~\eqref{eq:globaltime}, including the squared factor $(b^2+q)^2$ in $\hat g_{\sigma\sigma}$.
At the horizon $\Ncal=\Dcal^2$, and the induced volume element gives the entropy in~\eqref{eq:entropycharge}.

The angular metric block gives
\begin{equation}
 \hat g_{\sigma\sigma}=\frac{\Ncal}{\Xi^2x(b^2+q)^2}\,,\qquad
 \det\hat g_{(t,\sigma)}=-\frac{F}{H^2\Xi^2b^2}\,.
 \label{eq:metricblock}
\end{equation}
The remaining angular coefficient is $b/\Xi$, and the radial term is $(xb^2/F)\dd r^2$, equivalently $(b^2/4F)\dd x^2$.
In particular,
\begin{equation}
 g^{tt}=-H^{-2/5}\frac{\Ncal}{xb^2F}\,.
 \label{eq:globaltime}
\end{equation}
Thus $H,b,\Xi>0$, $F>0$ outside a simple horizon, and $\Ncal>0$ on and outside it imply $g^{tt}<0$ throughout the exterior.
The nonperiodic time coordinate is a global time function there, excluding closed causal curves.
With the standard Hopf identifications, the horizon is a smooth compact $S^5$.
Positivity of the polynomial coefficients will establish these conditions throughout the exterior.

\subsection{Thermodynamic quantities and volume}
For equal spins, define
\begin{equation}
 b_+=r_+^2+a^2\,,\qquad D_+=b_+^3+q(r_+^2-a^3g)\,,\qquad \Xi=1-a^2g^2\,.
\end{equation}
The horizon equation gives
\begin{equation}
 2m=\frac{(1+g^2r_+^2)b_+^3}{r_+^2}
 +qg^2(2r_+^2+3a^2)-\frac{2qga^3}{r_+^2}+\frac{q^2g^2}{r_+^2}\,.
 \label{eq:massparameter}
\end{equation}
The equal spin specialization of Chow's Equation~(3.26) is
\begin{align}
 M&=\frac{\pi^2}{8\Xi^3}\left[\frac{6m}{\Xi}-m+\frac{5q}{2}
 +\frac{3q}{2}\left(4-\Xi-\frac{2(1+2a^3g^3)}{\Xi}\right)\right]\,,
 \label{eq:mass}\\
 J&=\frac{\pi^2}{4\Xi^4}\left[a\left(m+\frac q2\right)-\frac{qga^2}{2}(1+ag)^2\right]\,,
 \label{eq:angularmomentum}\\
 S&=\frac{\pi^3D_+}{4\Xi^3r_+}\,,\qquad
 Q=Q_1+Q_2=\frac{\pi^2\sqrt{q(q+2m)}}{2\Xi^3}\,,
 \label{eq:entropycharge}\\
 T&=\frac{3(1+g^2r_+^2)r_+^2b_+^2-b_+^3+2q(g^2r_+^4+ga^3)-q^2g^2}{2\pi r_+D_+}\,,
 \label{eq:temperature}\\
 \Omega&=\frac{a[(1+g^2r_+^2)b_+^2+qg^2r_+^2]-qga^2}{D_+}\,,\qquad
 \Phi=\frac{r_+^2\sqrt{q(q+2m)}}{D_+}\,.
 \label{eq:potentials}
\end{align}
Substituting these expressions into~\eqref{eq:volume} gives a useful rational form.
Set $r_+=1$, $z=a^2$, $t=ag\ne0$, $X=1-t^2$, and $D=(1+z)^3+q(1-zt)$.
Then
\begin{equation}
 \frac V{\pi^3}=\frac{\Wcal}{30X^4D}\,,\qquad
 \frac A{\pi^3}=\frac D{X^3}\,,\qquad
 \Riso^{30}=\frac{\Wcal^5}{3125X^2D^{11}}\,,
 \label{eq:compactvolume}
\end{equation}
where $\Wcal=\Wcal_0+q\Wcal_1+q^2\Wcal_2+q^3\Wcal_3$ and
\begin{align}
 \Wcal_0&=(1+z)^6(5+3z-2t^2)\,,\nonumber\\
 \Wcal_1&=(1+z)^3(1-zt)(11+9z-2t^2)\,,\nonumber\\
 \Wcal_2&=-zt^3+t^2(9z^3+15z^2+6z+2)-11tz(z+1)+9z+7-\frac{z^2}{t}\,,\nonumber\\
 \Wcal_3&=1+2t^2-3zt^3\,.
 \label{eq:volumePolynomial}
\end{align}

At fixed bare $(r_+,a,q)$, the singular term gives
\begin{equation}
 V=-\frac{\pi^3q^2a^3}{30g[(r_+^2+a^2)^3+qr_+^2]}+O(1)\qquad(g\to0)\,.
 \label{eq:pole}
\end{equation}
The divergent flat limit was identified in~\cite{Cvetic:2010jb} and traced to odd-dimensional self-duality.
For $g,q>0$, this term lowers the volume for $a>0$ and raises it for $a<0$.
This statement concerns the pole, without classifying violations at arbitrary rotation.

The only term singular at $t=0$ is $-z^2/t$ in $\Wcal_2$.
It produces the term proportional to $-q^2a^3/g$ in~\eqref{eq:pole}.
For physical states with $X,D,M>0$, the original RII is violated exactly when
\begin{equation}
 \Wcal>0\,,\qquad \Wcal^5<3125X^2D^{11}\,.
 \label{eq:generalcriterion}
\end{equation}
On $0\leq u<1$, the intermediate violation criterion is equivalently
\begin{equation}
 \frac{\Wcal^5}{3125X^2D^{11}}(1-u)^2\left(1+\frac{2u}{3}\right)^3<1\,.
 \label{eq:generalintermediate}
\end{equation}
These algebraic criteria are imposed in addition to exterior regularity.

As an independent overlap check, at $q=0$ the compact formula above gives
\begin{equation}
 V_{q=0}=\frac{A r_+}{6}
 \left[1+\frac{3a^2(1+g^2r_+^2)}{5r_+^2\Xi}\right]\,,
 \label{eq:kerrvolumecheck}
\end{equation}
which is the equal spin specialization of the Kerr--AdS volume in Equation~(4.7) of~\cite{Cvetic:2010jb}.

The equivalence of~\eqref{eq:volume} and~\eqref{eq:volumederivative} follows from homogeneity and the first law at fixed $g$.
Under the length scaling~\eqref{eq:scaling}, the weights of $(M,S,J,Q)$ are $(4,5,5,4)$.
Euler's identity therefore gives
\begin{equation}
 g\bigl(M_g-TS_g-3\Omega J_g-\Phi Q_g\bigr)
 =5(TS+3\Omega J)+4\Phi Q-4M=2PV\,.
 \label{eq:volumehomogeneity}
\end{equation}
Since $P_g=2P/g$, the two expressions for the volume agree.

At fixed bare $(r_+,a,q)$, the coefficients linear in $g$ are
\begin{equation}
 \left.M_g\right|_{g=0}=-\frac{5\pi^2qa^3}{8r_+^2}\,,\qquad
 \left.S_g\right|_{g=0}=-\frac{\pi^3qa^3}{4r_+}\,,\qquad
 \left.J_g\right|_{g=0}=-\frac{\pi^2qa^2(r_+^2+2a^2)}{8r_+^2}\,.
 \label{eq:oddgcoefficients}
\end{equation}
Combining all terms of the first law yields
\begin{equation}
 \left[M_g-TS_g-3\Omega J_g-\Phi Q_g\right]_{g=0}
 =-\frac{\pi^2q^2a^3}{8[(r_+^2+a^2)^3+qr_+^2]}\,.
 \label{eq:oddgfirstlaw}
\end{equation}
Division by $P_g=15g/(4\pi)$ gives~\eqref{eq:pole}.

The physical state coordinates are nonsingular at the static limit of the family in~\eqref{eq:smallspinpath}.
In the full three-spin parameter space at $a_i=g=0$, their Jacobian factors into a block for charge and entropy and three angular directions, with
\begin{equation}
 \det\frac{\partial(S,Q^2)}{\partial(r_+,q)}
 =\frac{\pi^7}{16}(5r_+^8+7qr_+^4+2q^2)>0\,,\qquad
 \frac{\partial J_i}{\partial a_j}=\frac{\pi^2(r_+^4+q)}8\delta_{ij}\,.
 \label{eq:stateJacobian}
\end{equation}
Thus the limiting volume behavior is not caused by a degeneracy of the physical state coordinates.

\section{The small rotation family and exterior regularity}\label{sec:family}
For fixed $e>0$ and $0<\rho<1$, define
\begin{equation}
 v_0=\frac{(1+e)(e+5)}{30}\,,\quad C=\frac{e^2}{30(1+e)}\,,\quad
 W=\frac{(1+e)^{6/5}}6\,,\quad c=\frac{C}{v_0-\rho W}\,.
 \label{eq:cchoice}
\end{equation}
Strict concavity implies $v_0>W>0$, so $c>0$.
The family in the main text follows
\begin{equation}
 \alpha=\epsilon\,,\qquad h=c\epsilon^3\,,\qquad\epsilon>0\,.
 \label{eq:smallspinpath}
\end{equation}
At $r_+=1$, substitution into the exact expressions above gives
\begin{align}
 m&\to\frac12\,,&\frac S{\pi^3}&\to\frac{1+e}{4}\,,&T&\to\frac1{\pi(1+e)}\,,\nonumber\\
 \frac M{\pi^2}&\to\frac{5+8e}{16}\,,&\frac J{\pi^2}&=\frac{1+e}{8}\epsilon+O(\epsilon^3)\,,&
 \frac V{\pi^3}&\to v_0-\frac Cc=\rho W\,.
 \label{eq:jointlimits}
\end{align}
In the rational expression for $V$, the apparently singular factor $z^2/t$ is exactly $1/c$ on this path.
All these limits are therefore smooth in $\epsilon$, and $M,T,V>0$ and $\Riso<1$ hold for sufficiently small positive $\epsilon$.
The limit gives $\Riso\to\rho^{1/6}$, rather than the value of the static volume obtained by setting $a=g=0$ first.
The range of $c$ giving a strictly positive limiting volume and strict limiting RII violation is
\begin{equation}
 c_-<c<c_+\,,\qquad
 c_-=\frac{e^2}{(1+e)^2(e+5)}\,,\qquad
 c_+=\frac{e^2}{(1+e)^2[e+5-5(1+e)^{1/5}]}\,.
 \label{eq:cwindow}
\end{equation}
The endpoints are excluded because higher orders determine their behavior.
For any fixed $0<c<c_-$, the limiting volume is negative even though the regularity argument below still applies.
Such states are outside the positive volume domain of the isoperimetric comparison and are not used as counterexamples.

\subsection{Uniform exterior regularity}\label{sec:regularity}
Let $y=x-1$.
Along~\eqref{eq:smallspinpath}, the radial polynomial obeys
\begin{equation}
 F(x)\longrightarrow x^3-x\,,\qquad
 F(1+y)\longrightarrow2y+3y^2+y^3\,.
 \label{eq:Flimit}
\end{equation}
The constant term vanishes identically by the horizon equation.
The coefficients of $y$, $y^2$, and $y^3$ remain positive for sufficiently small $\epsilon$, while the coefficient of $y^4$ is exactly $g^2=c^2\epsilon^6>0$.
Thus $F(x)>0$ for every $x>1$, and $r_+=1$ is the simple outermost horizon.

The angular polynomial has the limit
\begin{equation}
 \Ncal(x)\longrightarrow x^2(x^2+e)^2\,.
 \label{eq:Nlimit}
\end{equation}
All seven coefficients in the expansion of the expression on the right about $x=1$ are strictly positive.
Their positivity persists for sufficiently small $\epsilon$, proving $\Ncal(x)>0$ for all $x\geq1$.
The remaining factors are positive, since $e>0$, $x\geq1$, and $\Xi=1-c^2\epsilon^8>0$ for sufficiently small $\epsilon$.
In particular, $x-a^3g=x-c\epsilon^6>0$ makes $\Dcal(x)>0$ throughout the exterior.
Also, $m\to1/2$ ensures that the charge parameter $q=2m\sinh^2\delta$ is realized by a real $\delta$.
Equation~\eqref{eq:metricblock} gives a global exterior time function.
The standard regular extension through the simple horizon and the usual Hopf identifications then give a smooth compact horizon.
Because the argument involves only finitely many positive polynomial coefficients, it applies uniformly throughout the unbounded exterior.
At each sufficiently small finite $\epsilon$, these strict coefficient inequalities and the strict thermodynamic inequalities persist in an open neighborhood within the equal spin, equal charge parameter space.

For every fixed $c$ in~\eqref{eq:cwindow}, the metric~\eqref{eq:fullmetric} approaches the same nonextremal asymptotically flat static charged geometry, with $m=1/2$ and $q=e$.
Convergence is smooth on compact exterior regions, with regular horizon coordinates used at $r=1$; it is not uniform convergence of the AdS asymptotics to flat asymptotics.
Nevertheless, $V/\pi^3\to v_0-C/c$ retains the path dependence in~\eqref{eq:jointlimits}.
Taking $a=0$ first instead gives $V/\pi^3=v_0$ and $\Riso^6=v_0/W>1$, consistently with~\eqref{eq:staticR}.
The endpoint therefore has a definite static-branch volume, but the volume of the full rotating family has no path-independent continuous extension there.
This geometric limit requires qualification of the unrestricted formulation of Conjecture~2 in~\cite{Mann:2026bkz}, whose discussion already flags subtleties in seven dimensions.
It does not supply a smooth thermodynamic extension of the full family to $P=0$, as assumed in that reference's definition of the asymptotically flat volume.

\section{Rotating bounds and the physical Kerr--AdS comparator}\label{sec:comparator}
Equation~\eqref{eq:jointlimits} gives $u=O(\epsilon^2)>0$.
Thus $0<u<1$ for sufficiently small positive $\epsilon$.
Since
\begin{equation}
 \frac{\dd}{\dd u}\log f(u)
 =\frac25\left(\frac1{1-u}-\frac1{1+2u/3}\right)>0\,,
 \label{eq:fmonotone}
\end{equation}
we have $f(u)>f(0)=1>\Riso^6$, proving violation of the intermediate bound.
Section~\ref{sec:smallcharge} gives a separate mechanism for intermediate violation with $\Riso>1$, controlled by an explicit limiting identity.

For the strong bound, consider the limiting target data
\begin{equation}
 J_i=0\,,\qquad M_0=\frac{\pi^2(5+8e)}{16}\,,\qquad
 V_*=\pi^3\rho W\,.
 \label{eq:targetlimit}
\end{equation}
A Schwarzschild--AdS$_7$ comparator with this mass and volume has
\begin{equation}
 r_K=(6\rho W)^{1/6}\,,\qquad
 g_K^2=\frac1{r_K^2}\left[\frac{5+8e}{5r_K^4}-1\right]>0\,.
 \label{eq:staticcomparator}
\end{equation}
Positivity follows from
\begin{equation}
 r_K^4=\rho^{2/3}(1+e)^{4/5}<(1+e)^{4/5}<1+\frac{8e}{5}\,.
\end{equation}
This comparator is nonextremal.
The equal spin Kerr--AdS map $(r_K,a_K,g_K)\mapsto(V_K,J_K,M_K)$ is locally invertible at $a_K=0$.
Indeed, using the standard Kerr thermodynamics~\cite{Gibbons:2004ai,Cvetic:2010jb}, its Jacobian there is
\begin{equation}
 \det\frac{\partial(V_K,J_K,M_K)}{\partial(r_K,a_K,g_K)}
 =\left(\pi^3r_K^5\right)
 \left[\frac{\pi^2r_K^4(1+g_K^2r_K^2)}8\right]
 \left(\frac{5\pi^2g_Kr_K^6}{8}\right)>0\,.
 \label{eq:IFT}
\end{equation}
The inverse function theorem supplies a smooth Kerr--AdS comparator matching the values of $M,J_i,V$ for sufficiently small positive $\epsilon$.
The conditions $r_K,g_K,T_K>0$ and $\Xi_K=1-a_K^2g_K^2>0$ persist from the static comparator.
The radial numerator $F_K(x)=(1+g_K^2x)(x+a_K^2)^3-2m_Kx$ obeys
\begin{equation}
 F_K''(x)=6(x+a_K^2)\bigl[1+g_K^2(2x+a_K^2)\bigr]>0
 \qquad(x>0)\,.
 \label{eq:kerrconvex}
\end{equation}
Since positive temperature gives $F_K'(r_K^2)>0$, the specified horizon is outermost.
The comparator is therefore a physical nonextremal Kerr--AdS black hole.

Its limiting entropy is particularly simple:
\begin{equation}
 S_0=\frac{\pi^3(1+e)}4\,,\qquad
 S_{K,0}=\frac{\pi^3r_K^5}4=\rho^{5/6}S_0\,.
 \label{eq:limitingentropies}
\end{equation}
Consequently,
\begin{equation}
 S-S_K\longrightarrow\frac{\pi^3(1+e)}4\bigl(1-\rho^{5/6}\bigr)>0\,.
 \label{eq:entropygap}
\end{equation}
The strict entropy difference persists for sufficiently small positive $\epsilon$, so the strong bound is violated at finite $g>0$.
Moreover, every physical Kerr--AdS comparator obeys the original RII~\cite{Cvetic:2010jb}, and hence
\begin{equation}
 S_K(M,J_i,V)\leq S_{\Schw}(V)<S\,.
 \label{eq:strongproof}
\end{equation}
The conclusion therefore does not depend on selecting a particular Kerr branch.

\section{Violations at small charge}\label{sec:smallcharge}
The construction in Section~\ref{sec:family} applies to every fixed $e>0$, so there is no positive charge threshold for violation.
The neutral and static limits themselves obey the original inequality.
For $q=0$, the solution is Kerr--AdS~\cite{Cvetic:2010jb}, while at $a=0$ the volume formula gives
\begin{equation}
 \Riso^{30}=\frac{(e+5)^5}{3125(e+1)}\geq1\,,
 \label{eq:staticR}
\end{equation}
by the binomial inequality.
A second joint limit produces violations of the intermediate bound even when the original RII holds.

Set $r_+=1$, fix $0<\alpha<\sqrt2$, and write $b=1+\alpha^2$.
Consider
\begin{equation}
 e=\epsilon\,,\qquad h=\kappa\epsilon^2\,,\qquad
 \kappa=\frac{g r_+^9}{q^2}\in(0,\infty)\quad\hbox{fixed}\,.
 \label{eq:smallchargepath}
\end{equation}
Substitution into the exact thermodynamics gives
\begin{align}
 \frac M{\pi^2}&\longrightarrow\frac{5b^3}{16}\,,&
 \frac J{\pi^2}&\longrightarrow\frac{\alpha b^3}{8}\,,&
 \frac A{\pi^3}&\longrightarrow b^3\,,\nonumber\\
 \frac V{\pi^3}&\longrightarrow
 v_\infty=\frac{b^3(5+3\alpha^2)}{30}-\frac{\alpha^3}{30\kappa b^3}\,.
 \label{eq:smallchargelimits}
\end{align}
The term proportional to $q^2a^3/g$ remains finite along this curve.
After substituting~\eqref{eq:smallchargepath}, the rational volume has a removable singularity at $\epsilon=0$, so the limiting expressions follow without an assumption about uniformity in charge.
The limiting volume is strictly positive and the original RII is strictly violated when
\begin{equation}
 \frac{\alpha^3}{b^6(5+3\alpha^2)}<\kappa<
 \frac{\alpha^3}{b^6[5+3\alpha^2-5b^{3/5}]}\,.
 \label{eq:smallchargewindow}
\end{equation}
Strict concavity gives $b^{3/5}<1+3\alpha^2/5$, so the upper denominator is positive and this interval is nonempty.
The endpoint cases are excluded because their limiting volume or limiting entropy difference vanishes.

The limiting geometry is a nonextremal asymptotically flat Kerr black hole with equal spins, with
\begin{equation}
 T\longrightarrow\frac{2-\alpha^2}{2\pi b}>0\,.
 \label{eq:smallchargeT}
\end{equation}
Let $y=x-1$.
Its radial polynomial has positive coefficients $b^2(2-\alpha^2)$, $3b$, and $1$ in powers $y,y^2,y^3$.
At sufficiently small positive $\epsilon$ these remain positive, and the quartic coefficient is $h^2>0$.
The limiting angular polynomial is
\begin{equation}
 \Ncal_0(x)=x(x+\alpha^2)^2\bigl[(x+\alpha^2)^3+\alpha^2b^3\bigr]\,.
 \label{eq:smallchargeN}
\end{equation}
All its coefficients about $x=1$ are strictly positive.
The same coefficient argument as in Section~\ref{sec:regularity} proves a regular causal exterior for sufficiently small $\epsilon>0$.
The remaining factors also stay positive: $m\to b^3/2$, $\Xi\to1$, and $x-a^3g>0$ for all $x\geq1$ once $\epsilon$ is sufficiently small.
Thus~\eqref{eq:smallchargewindow} describes regular finite AdS counterexamples with $T,V>0$.

For the intermediate inequality, it is useful to parameterize the finite volume reduction by
\begin{equation}
 \chi=\frac{\alpha^3}{5\kappa b^6}\,.
 \label{eq:smallchargeshift}
\end{equation}
The limiting ratio and angular variable are
\begin{equation}
 \Riso_\infty^6=\frac{5+3\alpha^2-5\chi}{5b^{3/5}}\,,\qquad
 u_\infty=\frac{3\alpha^2}{5+3\alpha^2-5\chi}\,.
 \label{eq:smallchargeRu}
\end{equation}
Positivity of $v_\infty$ requires only $\chi<1+3\alpha^2/5$.
The stronger condition $0<\chi<1$ ensures both $v_\infty>0$ and $0<u_\infty<1$.
In this range, direct substitution into~\eqref{eq:intermediate} gives
\begin{equation}
 \left[\frac{\Riso_\infty^6}{f(u_\infty)}\right]^5
 =(1-\chi)^2\left(1-\frac\chi b\right)^3<1\,.
 \label{eq:smallchargegap}
\end{equation}
This strict inequality persists at sufficiently small finite charge.
The resulting sufficient condition for intermediate violation is therefore
\begin{equation}
 \kappa>\frac{\alpha^3}{5b^6}\,,\qquad \kappa<\infty\quad\hbox{fixed}\,.
 \label{eq:smallchargeintermediate}
\end{equation}
In particular, choosing
\begin{equation}
 \kappa>\max\left\{
 \frac{\alpha^3}{5b^6},\,
 \frac{\alpha^3}{b^6[5+3\alpha^2-5b^{3/5}]}
 \right\}\,,
 \label{eq:intermediateonly}
\end{equation}
with $\kappa$ finite gives $\Riso>1$ while the intermediate bound fails, for all sufficiently small positive $\epsilon$.
This construction analytically separates the two inequalities.
At $\chi=0$, the limiting neutral asymptotically flat equal spin solution saturates the intermediate bound, as also follows directly from~\eqref{eq:smallchargegap}.
The solid boundary in Figure~1(b) of the main text is instead the saturation curve at finite $e=0.01$.
The condition~\eqref{eq:smallchargeintermediate} applies as $e\to0$ with $h=\kappa e^2$ and fixed finite $\kappa$; it is not a uniform statement in $\kappa$ about the finite charge boundary.

\section{Comparison with five-dimensional solutions}\label{sec:ads5}
The mechanism above does not extend directly to the standard rotating AdS$_5$ solutions of minimal or $U(1)^3$ gauged supergravity~\cite{Chong:2005hr,Wu:2011gq}.
Their thermodynamic quantities are smooth functions of $g^2$ near a regular nonextremal ungauged limit, while their Chern--Simons couplings are independent of $g$.
Since $P=3g^2/(4\pi)$, the numerator in the analogue of~\eqref{eq:volumederivative} is $O(g)$, and the thermodynamic volume has a finite limit as $g\to0$~\cite{Cvetic:2010jb}.
For the minimal theory, expanding the exact area and volume at $a/r_+=b/r_+=\epsilon$ and fixed $e_5=q/r_+^2$ gives $\Riso^{12}=1+2e_5^2\epsilon^2+O(\epsilon^4)$.
For $0<|e_5|<1$, the same positive leading correction persists along paths with $gr_+\to0$, so this family approaches the RII from above.
This excludes a direct analogue of our limiting construction, but does not establish the RII in other regimes of the five-dimensional rotating solutions.

\section{Finite examples}\label{app:benchmarks}
The analytic constructions can be checked at finite parameters without evaluating a small difference of terms in the Smarr numerator.
We use the compact volume formula~\eqref{eq:compactvolume} and set $r_+=1$.
Scripts and data for reproducing Figure~1 of the main text, Table~\ref{tab:benchmarks}, and the response functions below are provided as supplementary material in the \href{https://github.com/kevin-goldstein/isoperimetric-counterexample}{source archive} accompanying this manuscript.
For the family in Section~\ref{sec:family}, take $e=1$, $\rho=1/2$, and $\epsilon=1/10$.
The resulting parameters, denoted Example~A, are
\begin{equation}
 a=\frac1{10}\,,\qquad q=1\,,\qquad
 g=\frac{1}{1000\bigl(24-10\,2^{1/5}\bigr)}
 =7.991678137669438\ldots\times10^{-5}\,.
 \label{eq:benchmarkA}
\end{equation}
Example B lies in the small charge family with $\alpha=\kappa=1$ and $\epsilon=1/100$:
\begin{equation}
 a=1\,,\qquad q=\frac1{100}\,,\qquad g=\frac1{10000}\,.
 \label{eq:benchmarkB}
\end{equation}
Table~\ref{tab:benchmarks} gives the thermodynamic values.
Example A violates the original and intermediate inequalities, while Example~B satisfies the original RII and violates the intermediate bound.
\begin{table}[htb]
\begin{ruledtabular}
\begin{tabular}{ccc}
\textbf{Quantity} & \textbf{Example~A} & \textbf{Example~B}\\\hline
$M$ & $8.1125090655$ & $24.7233541421$\\
$J$ & $0.2504773437$ & $9.8819381998$\\
$Q$ & $7.0315318738$ & $1.3966448001$\\
$S$ & $15.7380180211$ & $62.0900631634$\\
$T$ & $0.1591312902$ & $0.0794781759$\\
$V/\pi^3$ & $0.2026377154$ & $2.1331732168$\\
$\Riso$ & $0.8966711006$ & $1.0087953394$\\
$\Riso^6$ & $0.5197554321$ & $1.0539461039$\\
$u$ & $0.0077337775$ & $0.3752157028$\\
$f(u)$ & $1.0000199720$ & $1.0556792236$
\end{tabular}
\end{ruledtabular}
\caption{\textsf{
Finite examples evaluated with $G_7=r_+=1$.
The angular momentum $J$ is the value of each of the three equal $J_i$.
The displayed values are rounded from calculations at 100-digit precision.}}
\label{tab:benchmarks}
\end{table}

Exterior regularity at these finite points can also be checked by simple bounds.
Writing $F(1+y)=\sum_{k=1}^4 f_k y^k$ and $\Ncal(1+y)=\sum_{k=0}^6 n_k y^k$, exact rational interval evaluation gives
\begin{equation}
 \begin{array}{c|cc}
 &\min_k f_k&\min_k n_k\\ \hline
 \text{A}&>6\times10^{-9}&>99/100\\
 \text{B}&=10^{-8}&>99/100
 \end{array}\,.
 \label{eq:benchmarkcoefficients}
\end{equation}
Together with $m,\Xi,H,\Dcal>0$, these inequalities establish a simple outermost horizon and a causal exterior at each point.
The same interval calculation verifies $T,V>0$ and the inequality signs stated above.
For Example~A, the only irrational input is enclosed by two consecutive rationals bounding $2^{1/5}$, whose fifth powers can be compared with $2$ using integer arithmetic.

A physical Kerr--AdS comparator for Example~A has
\begin{equation}
 (r_K,a_K,g_K)
 =(1.0251226235374\ldots,\ 0.0773002158595\ldots,\ 1.0999085737126\ldots)\,.
 \label{eq:benchmarkKerr}
\end{equation}
The normalized residuals in matching $M,J,V$ are below $10^{-90}$ before rounding.
Its temperature, rotation factor, and entropy ratio are
\begin{equation}
 T_K=0.8966759198\ldots\,,\qquad
 \Xi_K=0.9927710605\ldots\,,\qquad
 \frac{S}{S_K}=1.7252076881\ldots>1\,.
 \label{eq:benchmarkStrong}
\end{equation}
Thus Example~A also illustrates the strong violation.
The existence argument in Section~\ref{sec:comparator} is independent of this numerical matching.

\subsection{Response functions}
Super-entropic behavior has been conjectured to imply a negative heat capacity at constant volume~\cite{Johnson:2019mdp}.
The ensemble matters in making this comparison.
Even the static asymptotically flat limit need not have negative fixed-charge heat capacity: at $a=g=0$,
\begin{equation}
 C_Q=T\left(\frac{\partial S}{\partial T}\right)_Q
 =S\frac{5r_+^4+2q}{6q-r_+^4}\,,
 \label{eq:staticheat}
\end{equation}
which is positive for $e>1/6$ and negative for $e<1/6$.
This response is distinct from $C_{V,J_i,Q}$ at finite pressure.
The finite parameter evaluation below finds the latter positive, while the adiabatic compressibility at fixed $S,J_i,Q$ is negative.
Thus the negative-$C_V$ criterion does not describe this example in the specified ensemble, and positive heat capacity alone does not establish stability.
A full thermodynamic susceptibility analysis and a dynamical perturbation analysis remain separate questions.

The heat capacity and adiabatic compressibility require an explicit choice of fixed quantities.
All derivatives below use the linked coupling variation of Section~\ref{sec:setup}.
The two electric charges remain equal, so fixing their sum $Q$ fixes each charge separately within this sector.
For
\begin{equation}
 C_{V,J_i,Q}=T\left(\frac{\partial S}{\partial T}\right)_{V,J_i,Q}\,,\qquad
 \kappa_{S,J_i,Q}=-\frac1V\left(\frac{\partial V}{\partial P}\right)_{S,J_i,Q}\,,
 \label{eq:responseDefinitions}
\end{equation}
Example~A gives
\begin{equation}
 C_{V,J_i,Q}=22.49588148\ldots>0\,,\qquad
 \kappa_{S,J_i,Q}=-1.329834573\ldots\times10^8<0\,.
 \label{eq:benchmarkResponse}
\end{equation}
These derivatives follow by imposing the indicated constraints on variations of $(r_+,a,q,g)$.
Independent centered differences along nonlinear curves holding those quantities fixed agree with the derivative calculation to relative precision better than $10^{-25}$.
Positive heat capacity alone therefore does not establish thermodynamic stability; the adiabatic compressibility is negative in this extended ensemble.
Mann, Pourhassan, and Dehghani propose a broader connection between super-entropicity and instability that includes mechanical response~\cite{Mann:2026bkz}.
In the present ensemble the relevant necessary conditions include $\kappa_{S,J_i,Q}\geq0$.
Example~A violates the adiabatic condition and remains consistent with this broader proposal despite its positive $C_{V,J_i,Q}$.
Earlier charged BTZ-like examples also exhibit positive heat capacities with negative isothermal compressibility~\cite{Dehghani:2023yph}.
Our calculation diagnoses the mechanical response of this state; it does not determine the complete susceptibility matrix or its dynamical stability.

\section{Scale separation and embedding in eleven dimensions}\label{sec:scales}
The counterexamples have $h=gr_+\ll1$, so their horizons are small compared with the AdS radius.
This does not place them near the Planck scale.
The constructions in Sections~\ref{sec:family} and~\ref{sec:smallcharge}, including all regularity conditions, involve only the dimensionless parameters $(\alpha,e,h)$, and the scaling~\eqref{eq:scaling} leaves the horizon radius in units of $G_7^{1/5}$ free.

The seven-dimensional theory is the $U(1)^2$ truncation of maximal $SO(5)$ gauged supergravity~\cite{Pernici:1984xx}, which is a consistent truncation of eleven-dimensional supergravity on $S^4$~\cite{Nastase:1999kf}.
Every solution used here therefore lifts to eleven dimensions, where the black holes of this truncation describe the backreaction of $N$ coincident rotating M5-branes~\cite{Bobev:2023bxl}.
With the eleven-dimensional Planck length defined by $G_{11}=16\pi^7\ell_{11}^9$, the AdS$_7\times S^4$ vacuum with $N$ units of four-form flux has~\cite{Maldacena:1997re,Bobev:2023bxl}
\begin{equation}
 \frac1g=2\ell_{11}(\pi N)^{1/3}\,,\qquad R_{S^4}=\frac1{2g}\,,\qquad
 G_7g^5=\frac{3\pi^2}{16N^3}\,.
 \label{eq:Mtheoryscales}
\end{equation}
Restoring $G_7$ in $S=A/(4G_7)$, a black hole with given $(\alpha,e,h)$ has
\begin{equation}
 \frac{r_+}{\ell_{11}}=2h(\pi N)^{1/3}\,,\qquad
 S=\frac{4\pi}{3}\,\frac{A}{\pi^3r_+^5}\,N^3h^5\,,
 \label{eq:Mtheoryhorizon}
\end{equation}
where $A/(\pi^3r_+^5)$ tends to $1+e$ on the family~\eqref{eq:smallspinpath} and to $(1+\alpha^2)^3$ on~\eqref{eq:smallchargepath}.
The horizon is large in eleven-dimensional Planck units when
\begin{equation}
 N\gg\frac1{8\pi h^3}\,,
 \label{eq:Nwindow}
\end{equation}
and then $\ell_{11}\ll r_+\ll g^{-1}$.
On both families the solutions are nonextremal with $Tr_+$ of order one, and the curvature near the horizon is of order $r_+^{-2}$.
In the window~\eqref{eq:Nwindow} this curvature is far below the Planck scale and $S\gg1$, so the solutions lie within the regime of validity of classical two-derivative supergravity.
For Example~A the right side of~\eqref{eq:Nwindow} is approximately $7.8\times10^{10}$.
Along~\eqref{eq:smallspinpath} the required $N$ grows as $\epsilon^{-9}$, but every prescribed $\Riso<1$ is attained at finite $\epsilon$.

Two questions lie outside this statement.
First,~\eqref{eq:Mtheoryscales} shows that the variation of $g$ at fixed $G_7$ in~\eqref{eq:firstlaw} changes $N$.
Our results concern the two-derivative theory; a discussion of corrections to $V$ would first have to specify how the higher-derivative couplings vary with $g$.
Second, for $r_+\ll g^{-1}$ the horizon is also small compared with the internal $S^4$, over which the lifted solution extends.
Small Schwarzschild--AdS$_5\times S^5$ black holes have a Gregory--Laflamme instability on the internal sphere~\cite{Hubeny:2002xn}.
Whether the charged rotating solutions used here have an analogous instability is a question of dynamical stability in eleven dimensions, separate from the thermodynamic statements above, and is not addressed here.

\bibliography{refs}